%% file: main_clean.tex
\documentclass[conference]{IEEEtran}
\IEEEoverridecommandlockouts
\usepackage{cite}
\usepackage{amsmath,amssymb,amsfonts,amsthm,mathtools,bm}
\usepackage{algorithm}
\usepackage[noend]{algpseudocode}
\usepackage{eqparbox}
\usepackage{graphicx,booktabs,stfloats}
\usepackage{times,microtype,textcomp,xcolor,xspace}
\usepackage[shortlabels]{enumitem}
\usepackage[small]{caption}
\usepackage[hidelinks]{hyperref}
\providecommand{\mathbbm}[1]{\mathbf{#1}}
\newcommand{\OurAlg}{\textsc{InferCom}\xspace}
\DeclareMathOperator*{\argmax}{arg\,max}
\newtheorem{theorem}{Theorem}[section]
\newtheorem{lemma}[theorem]{Lemma}
\newtheorem{corollary}[theorem]{Corollary}

\newif\ifshowCRedits
\showCReditsfalse
\DeclareRobustCommand{\CRev}[1]{{\ifshowCRedits\color{blue}\fi#1}}
\begin{document}

\title{Inference-Centric Semantic Communication for
	Foundation-Model-Assisted Wireless Inference}

\author{
	\IEEEauthorblockN{
		Long Tan Le\textsuperscript{1},
		Phuong Tran\textsuperscript{1},
		Tran Ngoc Thinh\textsuperscript{2,*},
		and Nguyen H. Tran\textsuperscript{1}
	}
	\IEEEauthorblockA{
		\textsuperscript{1}School of Computer Science,
		The University of Sydney, Sydney, NSW 2006, Australia
	}
	\IEEEauthorblockA{
		\textsuperscript{2}Ho Chi Minh City University of Technology,
		Vietnam National University Ho Chi Minh City, Vietnam
	}
	\IEEEauthorblockA{
		Email: \textsuperscript{1}\{long.le, nguyenhoangtran.phuong, nguyen.tran\}@sydney.edu.au,
		\textsuperscript{2}tnthinh@hcmut.edu.vn
	}
	\IEEEauthorblockA{
		\textsuperscript{*}Corresponding author
	}
}

\maketitle

\setlength{\abovedisplayskip}{5pt plus 2pt minus 1pt}
\setlength{\belowdisplayskip}{5pt plus 2pt minus 1pt}
\setlength{\abovedisplayshortskip}{0pt plus 2pt}
\setlength{\belowdisplayshortskip}{4pt plus 2pt minus 1pt}


\input{sections_infocom_cameraready/introduction}
\begin{figure*}[t]
  \centering
  \includegraphics[width=0.9\linewidth,trim={0bp 48bp 0bp 55bp},clip]{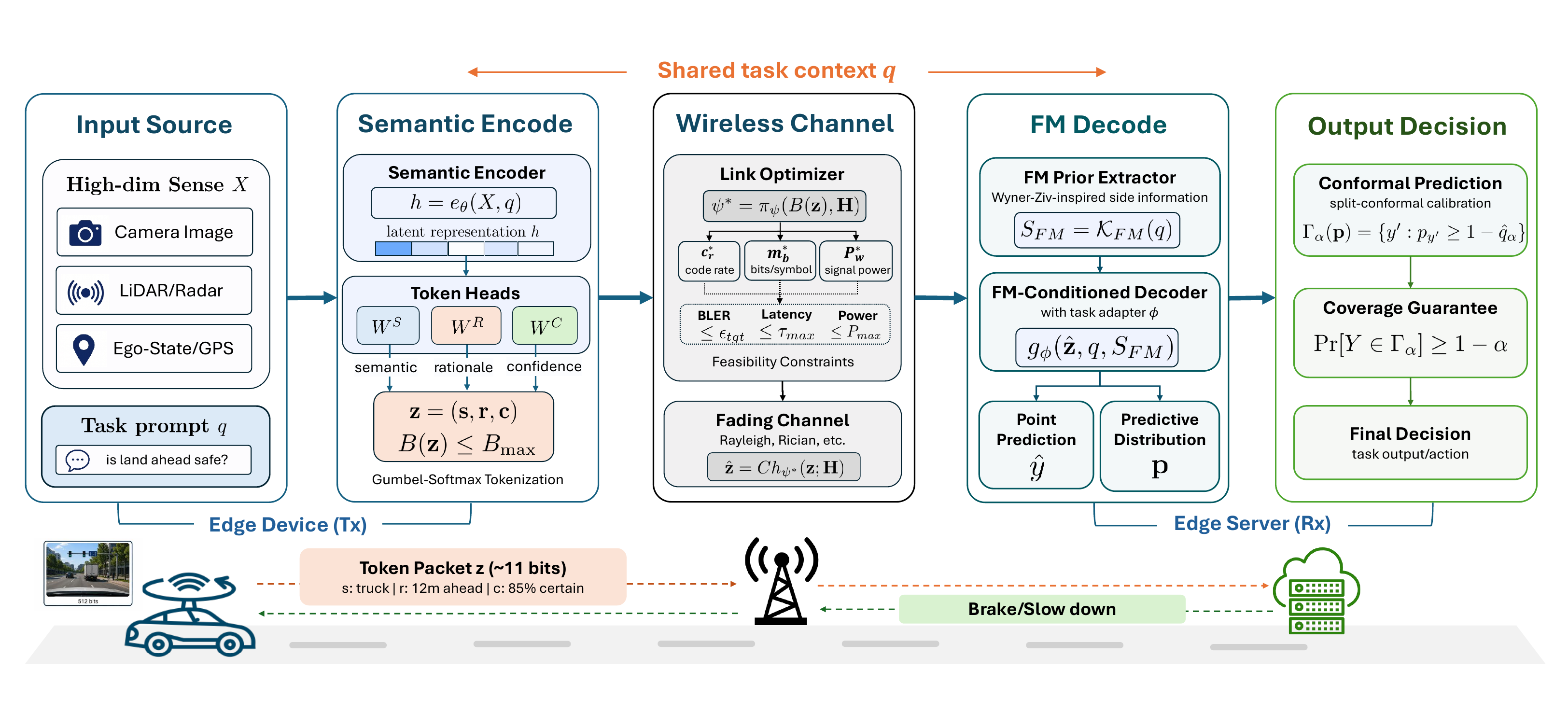}
  \caption{%
    \OurAlg system architecture.
    \textbf{Transmitter (Tx):} The semantic encoder $f_\theta$ maps the
    source--prompt pair $(X,q)$ to a discrete token payload
    $\mathbf{z}=(\mathbf{s},\mathbf{r},\mathbf{c})$.
    \textbf{Receiver (Rx):} The FM
    task decoder $g_\phi$ combines the recovered tokens $\hat{\mathbf{z}}$
    with its internal prior $S_{FM}$ to produce prediction $\hat{y}$
    without reconstructing $X$.
    \textbf{Link optimizer $\pi_\psi$:} Given $(\mathbf{z},\mathbf{H})$,
    selects $\psi^*$ \CRev{subject to} BLER, latency,
    and power constraints. \CRev{The SRC example is illustrative. The 11-bit label gives the estimated mean cost in Sec.~\ref{sec:experimental_setup}.}}
  \label{fig:system}
\end{figure*}
\input{sections_infocom_cameraready/related_work}

\input{sections_infocom_cameraready/problem_formulation_infocom_v2}
\input{sections_infocom_cameraready/theoretical_analysis_short}

\input{sections_infocom_cameraready/experiments_v3}
\input{sections_infocom_cameraready/conclusion}
\input{sections_infocom_cameraready/appendix_sketch_proofs}
\clearpage
\IEEEtriggeratref{17}
\bibliographystyle{IEEEtran}
\bibliography{sections_infocom_cameraready/references_camera_ready}

\end{document}

%% file: sections_infocom_cameraready/introduction.tex

\begin{abstract}

	Existing wireless semantic communication (SemCom) frameworks are largely reconstruction-oriented, often requiring full source representations for task execution at the receiver. This creates unnecessary overhead under stringent latency, power, and reliability constraints, and underutilizes AI-native receivers equipped with pre-trained foundation models (FMs) capable of inference from partial observations. We propose \OurAlg{}, an inference-centric SemCom framework that transmits the task-relevant
	residual information needed by an FM-assisted receiver. The transmitter encodes each source--prompt pair into a compact
	Semantic--Rationale--Confidence (SRC) payload that aligns with FM reasoning by exposing decision-critical semantic cues, prompt-specific rationale, and transmitter-side uncertainty. We show the FM prior enlarges the receiver's decoding class in a Wyner--Ziv-style sense, reducing the operational transmission rate required to reach a target task distortion. \OurAlg{} is
	formulated as a bilevel optimization problem: the upper level learns compact SRC representations for FM-driven inference, while the lower level optimizes coding rate, modulation, and transmit power under block-error-rate (BLER), latency, and power constraints. As an output-level reliability layer, we apply split conformal prediction to
	quantify inference uncertainty beyond physical-layer BLER. Experiments on visual question answering, vehicular perception, and industrial fault diagnosis demonstrate higher task utility per transmitted bit than conventional baselines while satisfying reliability requirements.
\end{abstract}


\section{Introduction}
\label{sec:intro}

As wireless networks evolve toward sixth-generation (6G) systems,
edge applications such as autonomous driving, industrial monitoring,
and collaborative robotics require devices to deliver task-relevant
information from high-dimensional observations under stringent
spectrum, energy, latency, and reliability
constraints~\cite{saad2020vision6g}.
Semantic communication (SemCom) addresses this by shifting the
objective from raw bit delivery to task-relevant meaning
transmission~\cite{qin2021semantic,deepSC}, and deep joint
source--channel coding (JSCC)~\cite{deepJSCC,deepJSCC_feedback}
and multimodal task-oriented frameworks~\cite{udeepSC} have
demonstrated that learned representations improve communication
efficiency under bandwidth and channel impairments.
Despite these advances, most SemCom systems still follow a source-centric view: the transmitter learns a compressed representation of the observed source, and the receiver decodes this representation for reconstruction or task inference. This view becomes restrictive when the receiver is equipped with a foundation model (FM) that already contains broad visual, linguistic, and domain-level priors from large-scale pre-training~\cite{bommasani2021foundation_models}. In such AI-native receivers, communication should not only ask what semantic representation of the source should be transmitted, but also what task-relevant evidence remains missing after the receiver-side FM prior has been taken into account. Accordingly, the transmitter
need only send \emph{sample-specific residual evidence} that complements the FM prior for the current prompt. This suggests a Wyner--Ziv-type rate reduction: the FM prior acts as decoder-side inference information, so the operational bit budget required to reach a target task distortion can be reduced when the FM prior is available~\cite{wyner1976rate}. In practice, it requires the transmitter to produce a payload structured as an inference-steering signal for the FM-assisted receiver, rather than as a standalone latent representation for conventional decoding.

Existing SemCom designs face two further limitations in this
setting.
First, continuous latent features are difficult to interpret, discretize,
and protect using practical channel-coding mechanisms, and they do not
naturally match the token- and prompt-based interfaces through which
modern FMs consume information~\cite{ma2023explainable_semcom,bommasani2021foundation_models}.
Second, {learned source--channel SemCom systems
	often incorporate block-error rate (BLER), latency, and transmit power
	as soft training penalties~\cite{deepJSCC,ofdm_deepjscc,udeepSC}.
	The resulting model may still violate these requirements on individual
	channel realizations, which is undesirable for mission-critical edge
	inference.}
Furthermore, {physical-layer reliability alone does not
	ensure inference-level reliability. Even when the payload is decoded
	successfully, the receiver may produce overconfident or miscalibrated
	predictions under semantic ambiguity or domain shift, thus motivating a statistically reliable prediction set rather than a point estimate
	alone}~\cite{conformal_prediction}.

To address these challenges, we propose \emph{\underline{Infer}ence-Centric
	Semantic \underline{Com}munication} (\OurAlg{}), a framework that treats communication as residual evidence delivery for FM-assisted inference. As shown in Fig.~\ref{fig:system}, the transmitter sends a compact \emph{Semantic--Rationale--Confidence (SRC)} payload whose semantic tokens convey decision-critical cues observed at the transmitter, rationale tokens provide prompt-aligned supporting evidence, and confidence bits describe transmitter-side uncertainty. The receiver then combines the recovered SRC payload with its FM prior to infer the task output directly, without reconstructing the source.
A key challenge lies in the mismatch of operating
timescales: semantic representation learning occurs over the
data distribution, whereas physical-layer resource allocation
must adapt to instantaneous channel realizations. \OurAlg{}
addresses this via a bilevel optimization framework, wherein the
upper level learns compact SRC representations for FM-driven
inference, and the lower level optimizes coding rate, modulation
order, and transmit power to satisfy hard BLER, latency, and
power constraints on a per-transmission basis.
We further incorporate split conformal prediction as a lightweight
post-decoding calibration layer, providing output-level uncertainty
quantification complementary to physical-layer BLER.
The main contributions are as follows.
\begin{itemize}
	\item We propose an FM-assisted inference-centric SemCom
	framework. The receiver-side FM is modeled as decoder-side information. {This yields a \emph{residual-evidence} paradigm, where the transmitter sends only task-specific information missing from the FM prior, and thus reduces the required transmission rate for a target task.}
	
	\item We design a task-conditioned SRC payload that encodes
	semantic cues, prompt-aligned rationale, and
	transmitter-side uncertainty.
	{This aligns with FM reasoning     and enables efficient inference without source reconstruction.}
	
	
	\item We formulate a bilevel program in which  BLER, latency, and power enter as per-transmission constraints of the lower-level problem. We then analyze the resulting task--resource gradient tension and the budget advantage of channel-adaptive over channel-independent allocation.
	
	\item We evaluate \OurAlg{} on visual question answering,
	V2X perception, and industrial diagnosis.
	The results show higher task utility per bit than
	conventional baselines under strict reliability constraints.
\end{itemize}

%% file: sections_infocom_cameraready/related_work.tex

\section{Related Work}
\label{sec:related_work}

\textbf{Semantic Communication and Learned Source--Channel Coding.}
Early neural SemCom systems showed that deep encoders and decoders
can learn compact representations for text, speech, and image
transmission under noisy
channels~\cite{deepSC, deepJSCC,deepJSCC_feedback},
and subsequent work extended this to multimodal signals, adaptive
rate control, and resource-constrained wireless
environments~\cite{udeepSC,adaptive_semcom,semcom_survey_2023}.
However, most existing SemCom systems still treat the receiver as
a trainable task decoder that infers the output from the transmitted
features alone, either through reconstruction-oriented
coding~\cite{deepJSCC,JSCC_Token,generative_semcom_survey} or
task-oriented feature
compression~\cite{task_oriented_semcom,udeepSC,classification_semcom}.
\CRev{These designs need not account for} the case where part of the task-relevant
knowledge is already available at the receiver through a pre-trained
FM.

\textbf{Foundation Models and Generative Priors for Communication.} Large-model-based SemCom frameworks use the representation and
reasoning capabilities of pre-trained models to improve semantic
extraction, knowledge sharing, and multimodal reconstruction~\cite{wasecom,large_ai_model_semcom,llm_sc_2025}.
Generative semantic communication further exploits diffusion models
and cross-modal priors to recover high-quality outputs from compact
semantic
descriptors~\cite{generative_semcom_survey,xu2024generative}.
\CRev{Both Knowledge-Driven Communication (KDC)~\cite{chen2026kdc} and
\OurAlg{} exploit pretrained knowledge at the receiver. KDC prioritizes
task-relevant tokens and uses accumulated context to restore missing
sensor data. \OurAlg{} treats the receiver’s pretrained prior and the shared prompt as decoder-side information. It learns an SRC payload to convey observation-specific evidence that helps resolve ambiguity and supports direct task inference. Its bilevel formulation couples payload learning with channel-adaptive selection of coding rate, modulation order, and transmit power.

}


\textbf{Wireless-constrained inference.}
Wireless edge inference studies how AI workloads are scheduled, partitioned, and served under communication and computation
constraints~\cite{edge_inference_survey,split_inference, qllms_infocom2025,timely_multitask_infocom2025}. These works are
orthogonal to the present study: they typically assume that inputs
or extracted features are already available at the edge, leaving
open what residual semantic evidence should be transmitted in the
first place under BLER, latency, and power feasibility.

%% file: sections_infocom_cameraready/problem_formulation_infocom_v2.tex
\section{Inference-Centric Semantic Communication}
\label{sec:system}

\subsection{System Model and Problem Formulation}
\label{sec:system_model}

We consider a wireless edge inference system in which a
resource-constrained transmitter (Tx) communicates with a receiver (Rx) equipped with a pre-trained foundation model (FM). The objective is reliable \emph{task inference} without source reconstruction at the \CRev{Rx}. This setting is motivated by AI-native 6G edge
deployments~\cite{saad2020vision6g}, in which lightweight sensing devices, like cameras, LiDAR units, or industrial sensors, observe high-dimensional local data but lack the bandwidth, energy, or latency budget to transmit full observations, while the Rx (e.g., a roadside unit or edge server) hosts a capable pre-trained FM. Fig.~\ref{fig:system} illustrates such a scenario: a delivery robot navigating a shared pedestrian space cannot transmit or locally process its full image stream; instead, it sends a compact semantic payload to a roadside edge server whose FM reasons about the scene and returns a
navigation decision (e.g., stop, slow, or proceed).\looseness=-1\relax

\subsubsection*{Notation}
Let $\mathcal{X}$, $\mathcal{Q}$, and $\mathcal{Y}$ denote the
source, prompt, and task-output spaces, respectively.
For each communication instance, the Tx observes a source--prompt
pair $(X,q)\in\mathcal{X}\times\mathcal{Q}$, where $X\in\mathcal{X}$
is the local observation and $q\in\mathcal{Q}$ specifies the
inference intent. The Rx produces a task prediction $\hat{y}\in\mathcal{Y}$; a reference \CRev{class label} $y\in\mathcal{Y}$ is available during training and evaluation.
The prompt $q$ is \CRev{assumed known at both ends}, which holds when the query originates at the receiver application or is conveyed over a low-rate control channel~\cite{semcom_survey_2023}.

\subsubsection*{Semantic encoder and SRC payload}
Because the Tx cannot transmit the full source $X$ within its
resource budget, it uses a semantic encoder
$f_{\theta}:\mathcal{X}\times\mathcal{Q}\to\mathcal{Z}$,
parameterized by $\theta$, to produce a compact structured payload
\begin{equation}
  \mathbf{z}
  =
  f_{\theta}(X,q)
  =
  (\mathbf{s},\mathbf{r},\mathbf{c})
  \;\in\;
  \mathcal{Z},
  \label{eq:src}
\end{equation}
where $\mathcal{Z}=\{1,\ldots,V_S\}^{n_s}\times\{1,\ldots,V_R\}^{n_r}
\times\{0,1\}^{b_c}$
is the structured payload space.
Here $\mathbf{s}\in\{1,\ldots,V_S\}^{n_s}$ is a length-$n_s$
sequence of semantic tokens over a vocabulary of size $V_S$;
$\mathbf{r}\in\{1,\ldots,V_R\}^{n_r}$ is a length-$n_r$ sequence
of rationale tokens over a vocabulary of size $V_R$;
and $\mathbf{c}\in\{0,1\}^{b_c}$ is a $b_c$-bit confidence vector.
Together, $(\mathbf{s},\mathbf{r},\mathbf{c})$ constitute the
\emph{Semantic--Rationale--Confidence} (SRC) payload:
$\mathbf{s}$ identifies task-relevant content observed at the Tx,
$\mathbf{r}$ encodes prompt-dependent supporting evidence, and
$\mathbf{c}$ \CRev{is intended to convey} Tx-side uncertainty.
The detailed construction of the SRC payload is given in
Sec.~\ref{sec:tokens}.

\subsubsection*{Physical-layer transmission}
The payload $\mathbf{z}$ is transmitted under a resource vector
$\psi=(c_r,m_b,P_w)$, where $c_r\in\mathcal{C}\subset(0,1]$ is
the Forward Error Correction (FEC) coding rate, $m_b\in\mathcal{M}$ is the modulation order (bits per symbol), and $P_w\in[0,P_{\max}]$ is the transmit power. The \CRev{resource domain} is 
\(
\Psi = \mathcal{C} \times \mathcal{M} \times [0,P_{\max}].
\)
{
The resource vector is selected by a channel-aware link-adaptation
policy $\pi:\mathcal{Z}\times\mathcal{H}\to\Psi$, mapping the SRC
payload $\mathbf{z}$ and channel state $\mathbf{H}$ to an allocation
$\psi=\pi(\mathbf{z},\mathbf{H})$ \CRev{from the feasible subset $\Psi(\mathbf{z},\mathbf{H})$ in~\eqref{eq:feasible_set}, when nonempty.}}
After equalization, demodulation, and decoding, the receiver obtains
  $\hat{\mathbf{z}} = \mathrm{Ch}_{\psi}(\mathbf{z};\mathbf{H}),$
where $\mathrm{Ch}_{\psi}(\cdot)$ abstracts the end-to-end
transmit--receive chain under $\psi$.


\subsubsection*{FM-assisted decoder}
The Rx combines the recovered payload $\hat{\mathbf{z}}$, prompt
$q$, and FM prior $S_{\mathrm{FM}}$ to produce the task output:
\begin{equation}
    (\hat{y},\mathbf{p})
    =
    g_{\phi}(\hat{\mathbf{z}},q,S_{\mathrm{FM}}),
  \label{eq:decoder}
\end{equation}
where $g_{\phi}$ is a trainable lightweight adapter on top of the
frozen receiver-side FM, parameterized by $\phi$, and $\mathbf{p}\in\Delta^{|\mathcal{Y}|-1}$ is the
predictive probability vector over $\mathcal{Y}$, satisfying
$p_{y'}\geq 0$ and $\sum_{y'\in\mathcal{Y}}p_{y'}=1$.
The per-sample task loss is the standard cross-entropy between the
one-hot label $\mathbf{e}_y\in\{0,1\}^{|\mathcal{Y}|}$ and the
predictive distribution $\mathbf{p}$:
\begin{equation}
  \mathcal{L}_{\mathrm{task}}(\mathbf{p},y)
  =
  -\sum\nolimits_{k\in\mathcal{Y}} e_{y,k}\log p_k
  =
  -\log p_y,
  \label{eq:task_loss}
\end{equation}
where $e_{y,k}=\mathbbm{1}[k=y]$ is the $k$-th entry of
$\mathbf{e}_y$. 

\subsubsection*{System objective}
{We consider joint samples $(X,q,y)$ from the task distribution $\mathcal{D}_{\mathrm{task}}$ and channel realizations $\mathbf{H}$ from $\mathcal{D}_{\mathrm{ch}}$, assumed independent, and denote $(X,q,y,\mathbf{H})\sim\mathcal{D}$.}
The effective coded transmission cost under coding rate $c_r$ is
$R_{\mathrm{eff}}(\mathbf{z},c_r)=B(\mathbf{z})/c_r$,
where $B(\mathbf{z})\in\mathbb{R}_+$ is the entropy-adaptive
SRC bit budget defined in Sec.~\ref{sec:tokens},
and the latency and BLER estimators
$\widehat{\ell}(\mathbf{z},\psi):\mathcal{Z}\times\Psi\to\mathbb{R}_+$ and
$\widehat{\mathrm{BLER}}(\mathbf{z},\psi,\mathbf{H}):\mathcal{Z}\times\Psi\times\mathcal{H}\to[0,1]$
are detailed in Sec.~\ref{sec:phy_feasibility}.
The joint design problem is as follows.
\begin{subequations}
\label{eq:system_problem}
\begin{align}
  \min_{\theta,\phi,\pi}\;&
    \mathbb{E}_{\mathcal{D}}
    \!\left[
    \mathcal{L}_{\mathrm{task}}(\mathbf{p},y)
    +
    \lambda R_{\mathrm{eff}}(\mathbf{z},c_r)
    +
    \mathcal{L}_{\mathrm{cov}}(\theta,\phi)
  \right]
  \label{eq:system_obj}\\
  \mathrm{s.t.}\;&
  \mathbf{z}=f_{\theta}(X,q),\quad
  \psi=\pi(\mathbf{z},\mathbf{H}),
  \nonumber\\
  &\hat{\mathbf{z}}=\mathrm{Ch}_{\psi}(\mathbf{z};\mathbf{H}),
  \quad
  (\hat{y},\mathbf{p})=g_{\phi}(\hat{\mathbf{z}},q,S_{\mathrm{FM}}),
  \nonumber\\
  &0\leq P_w\leq P_{\max},\;
   c_r\in\mathcal{C},\;
   m_b\in\mathcal{M},
  \nonumber\\
  &\widehat{\ell}(\mathbf{z},\psi)\leq\tau_{\max},\quad
   \widehat{\mathrm{BLER}}(\mathbf{z},\psi,\mathbf{H})
   \leq\epsilon_{\mathrm{tgt}}.
  \label{eq:system_phy}
\end{align}
\end{subequations}
Here, $\mathcal{L}_{\mathrm{cov}}$ denotes an inference-reliability training regularizer, detailed in Sec.~\ref{sec:conformal}. $\lambda>0$ controls the task-utility--communication-efficiency trade-off, $\tau_{\max}$ is the latency deadline, and $\epsilon_{\mathrm{tgt}}$ is the target block error rate.
The latency and BLER constraints in~\eqref{eq:system_phy} couple
the semantic payload to the wireless link. Increasing
$B(\mathbf{z})$ can improve inference by preserving richer task
evidence, but also raises the effective rate $R_{\mathrm{eff}}$,
increases latency $\widehat{\ell}(\mathbf{z},\psi)$, and tightens the BLER
constraint. Moreover, $(\theta,\phi)$ are trained over the data
distribution and evolve slowly, whereas $\psi$ must be selected
per transmission based on instantaneous channel conditions.
A flat joint formulation thus mixes incompatible timescales,
motivating the bilevel decomposition in Sec.~\ref{sec:bilevel}.

\begin{figure}[t]
  \centering
  \includegraphics[width=0.92\linewidth,trim={0bp 18bp 0bp 21bp},clip]{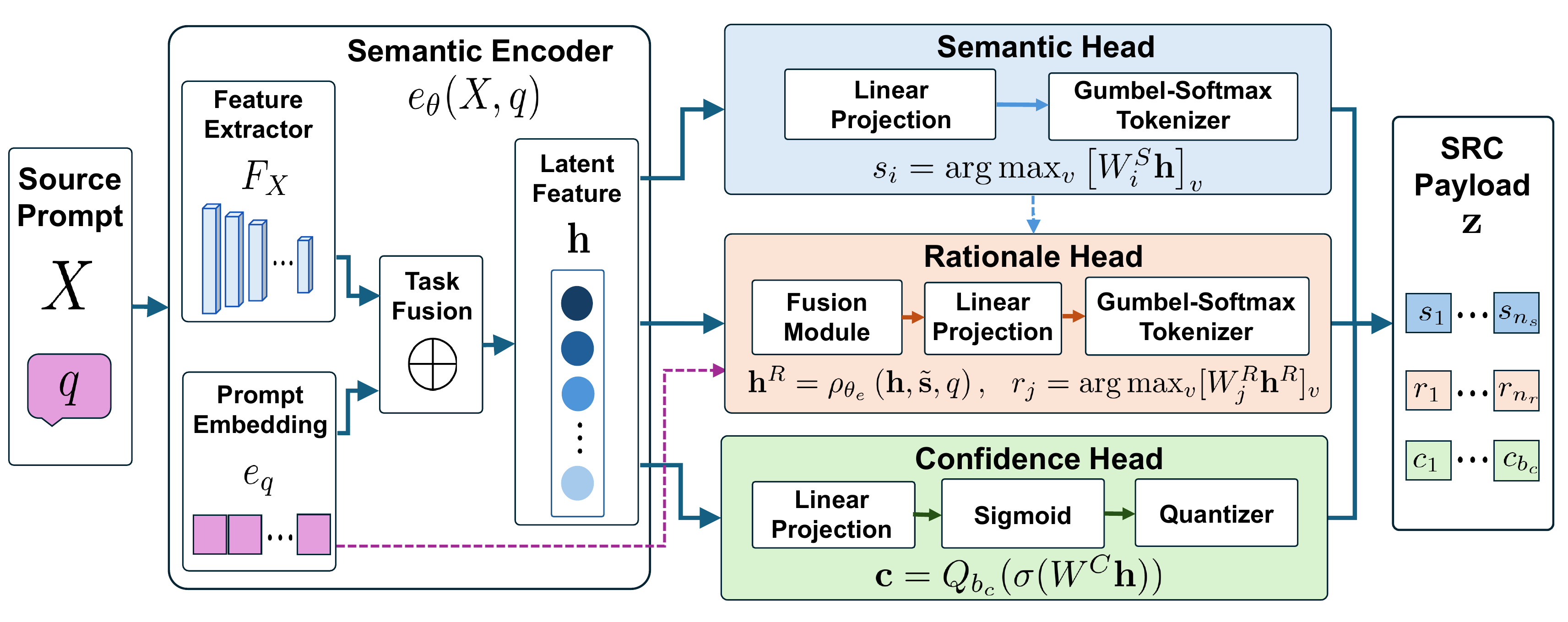}
  \caption{SRC payload generation. The source--prompt pair $(X,q)$
  is encoded into a latent representation
  $\mathbf{h}$, from which three specialized heads
  extract tokens for semantic $\mathbf{s}$, rationale
  $\mathbf{r}$, and confidence $\mathbf{c}$.}
  \label{fig:src}
  
\end{figure}

\subsection{FM Prior as Decoder-Side Information}
\label{sec:fm_prior}
 
Since the Rx FM encodes task-relevant knowledge from large-scale
pre-training,  the communication payload need not represent the entire source; it only needs to convey evidence specific to the current observation and not already resolved by the FM prior. We refer to this as \emph{residual evidence transmission}, formalized as follows:
\begin{equation}
S_{\mathrm{FM}} = K_{\mathrm{FM}}(q,\mathcal{K}),
  \label{eq:fm_prior}
\end{equation}
where $K_{\mathrm{FM}}(\cdot)$ is a frozen prompt-conditioned prior-extraction operator and $\mathcal{K}$ denotes optional receiver-side context such as label descriptions, domain rules, or retrieved knowledge.
The operator $K_{\mathrm{FM}}(\cdot)$ does not reconstruct the source $X$; it extracts task-relevant prior knowledge independent of the Tx's observation, so the SRC payload $\mathbf{z}$ must carry the sample-specific evidence that $S_{\mathrm{FM}}$ cannot provide.


 
\subsubsection*{FM Prior as Decoder-Side Knowledge}
\OurAlg{} draws on the same intuition as Wyner--Ziv
coding~\cite{wyner1976rate}, where decoder-side information reduces the required transmission rate, with the key distinction that the side information here is \emph{inference-oriented} rather than reconstruction-oriented. The receiver-side FM together with optional
context $\mathcal{K}$ plays this role, supplied in prompt-conditioned form as in Eq.~\eqref{eq:fm_prior}.
{

Let $d_{\mathrm{task}}\bigl((\hat{y},\mathbf{p}),y\bigr)$ denote a
task-level distortion measure (e.g., negative log-likelihood for
classification, squared error for regression).
Let $\mathcal{G}_0$ be the class of decoders using only
$(\hat{\mathbf{z}},q)$, and $\mathcal{G}_{\mathrm{FM}}$ the class
of FM-assisted decoders that additionally use $S_{\mathrm{FM}}$.
Since an FM-assisted decoder can ignore $S_{\mathrm{FM}}$,
$\mathcal{G}_0\subseteq\mathcal{G}_{\mathrm{FM}}$.
For a target distortion $D\in\mathbb{R}_+$, define the minimum
operational SRC bit budget under a decoder class $\mathcal{G}$ as
\begin{equation}
\begin{aligned}
R(D;\mathcal{G})
=
\inf_{f,\,g\in\mathcal{G}}
\left\{
R:\;
\mathbb{E}[d_{\mathrm{task}}]\leq D,\;
\mathbb{E}[B(\mathbf{z})]\leq R
\right\}.
\end{aligned}
\label{eq:r_general}
\end{equation}
Accordingly, denote $R_{\mathrm{task}}(D)=R(D;\mathcal{G}_0)$ and
$R_{\mathrm{inf}}(D)=R(D;\mathcal{G}_{\mathrm{FM}})$.
Since $\mathcal{G}_0\subseteq\mathcal{G}_{\mathrm{FM}}$, it follows
that
\begin{equation}
  R_{\mathrm{inf}}(D)\leq R_{\mathrm{task}}(D),
\end{equation}
with inference-aware rate reduction
$\Delta R(D)\triangleq R_{\mathrm{task}}(D)-R_{\mathrm{inf}}(D)\geq 0$.
The magnitude of $\Delta R(D)$ depends on how well
$(q,S_{\mathrm{FM}})$ resolves the task.}
This ordering implies that when the FM prior captures part of the
task-relevant information, the same distortion \CRev{may be achieved} with
smaller $B(\mathbf{z})$, reducing $R_{\mathrm{eff}}$ and relaxing
the constraints in~\eqref{eq:system_phy}.
Accordingly, the SRC payload is designed as an
\emph{inference-steering signal that complements the FM prior}.

\subsection{SRC Token Payload}
\label{sec:tokens}
 
As illustrated in Fig.~\ref{fig:src}, \OurAlg{} structures the
transmitted evidence as a three-component SRC payload.
The design serves a dual purpose: it provides a discrete,
bitrate-accountable message for wireless transmission and an
FM-compatible evidence interface that enables the Rx FM to combine
prior knowledge with sample-specific observations.
The trainable SRC generator $f_\theta$ consists of a
task-conditioned representation module and three lightweight output
heads, parameterized by
$\theta=\{\theta_e,\mathbf{W}^S,\mathbf{W}^R,W^C\}$, where
$\theta_e$ covers the shared representation,
$\mathbf{W}^S=\{W^S_i\}_{i=1}^{n_s}$ the semantic heads,
$\mathbf{W}^R=\{W^R_j\}_{j=1}^{n_r}$ the rationale heads, and
$W^C$ the confidence head.
Given $(X,q)$, the shared module produces a task-conditioned latent vector
\begin{equation}
    \mathbf{h}=e_{\theta_e}(X,q)\in\mathbb{R}^{d},
    \label{eq:latent}
\end{equation}
where $d\in\mathbb{Z}_{+}$ is the shared latent dimension. The semantic
heads use projections $W_i^{S}\in\mathbb{R}^{V_S\times d}$, the rationale
heads use projections $W_j^{R}\in\mathbb{R}^{V_R\times d_R}$, and the
confidence head uses $W^{C}\in\mathbb{R}^{b_c\times d}$. The semantic-token
embedding and prompt embedding are mapped to a common rationale space,
i.e.,
$\mathrm{Emb}^{S}(\tilde{\mathbf{s}})\in\mathbb{R}^{d_R}$ and
$\mathrm{Emb}^{q}(q)\in\mathbb{R}^{d_R}$, so that the rationale-conditioned
state satisfies $\mathbf{h}^{R}\in\mathbb{R}^{d_R}$.
 
\subsubsection{Semantic Tokens}
The semantic head identifies task-relevant content in $X$.
For each position $i=1,\ldots,n_s$, a linear projection
$W^S_i\in\mathbb{R}^{V_S\times d}$ followed by a softmax yields
a categorical distribution
$\boldsymbol{\pi}^S_i=\mathrm{softmax}(W^S_i\mathbf{h})
\in\Delta^{V_S-1}$
over a vocabulary of size $V_S$, and the \CRev{candidate} token is
\begin{equation}
  s_i
  =
  \underset{{v\in\{1,\ldots,V_S\}}}{\argmax}~\pi^S_{i,v},
  \quad
  \mathbf{s}=(s_1,\ldots,s_{n_s})
  \in\{1,\ldots,V_S\}^{n_s}.
  \label{eq:sem_tokens}
\end{equation}
These tokens encode the evidence in $X$ relevant to $q$ and not
already resolved by the FM prior, such as object categories,
operating states, or event indicators.
 
\subsubsection{Rationale Tokens}
The rationale head specifies how the semantic evidence should be
interpreted under the current query.
Let $\tilde{\mathbf{s}}\in\{0,1\}^{n_s\times V_S}$ denote the
semantic-token representation, where each row is the one-hot
encoding of $s_i$ at deployment and a Gumbel--Softmax
relaxation~\cite{gumbel_softmax} of $\boldsymbol{\pi}^S_i$ during
training.
The representation module forms a rationale-conditioned state
\begin{equation}
  \mathbf{h}^R
  =
  \rho_{\theta_e}\!\bigl(
    \mathbf{h},\;
    \mathrm{Emb}_S(\tilde{\mathbf{s}}),\;
    \mathrm{Emb}_q(q)
  \bigr)
  \in\mathbb{R}^{d_R},
  \label{eq:rat_state}
\end{equation}
where $\rho_{\theta_e}(\cdot)$ is a trainable fusion function,
$d_R\in\mathbb{Z}_+$ is the rationale state dimension,
$\mathrm{Emb}_S:\{0,1\}^{n_s\times V_S}\to\mathbb{R}^{d_R}$ is the
semantic-token embedding, and
$\mathrm{Emb}_q:\mathcal{Q}\to\mathbb{R}^{d_R}$ is the prompt
embedding.
Given a projection
$W^R_j\in\mathbb{R}^{V_R\times d_R}$, a softmax gives
$\boldsymbol{\pi}^R_j=\mathrm{softmax}(W^R_j\mathbf{h}^R)
\in\Delta^{V_R-1}$  $\forall j=1,\ldots,n_r$,
and the transmitted token is
\begin{equation}
  r_j
  =
  \underset{{v\in\{1,\ldots,V_R\}}}{\argmax}~\pi^R_{j,v},
  ~~
  \mathbf{r}=(r_1,\ldots,r_{n_r})
  \in\{1,\ldots,V_R\}^{n_r}.
  \label{eq:rat_tokens}
\end{equation}
This two-stage construction conditions the rationale on both the
semantic output $\tilde{\mathbf{s}}$ and the prompt, so that the
same semantic content can carry different task implications under
different queries. For example, a pedestrian token may yield
different rationale tokens depending on whether the pedestrian is
crossing, occluded, or stationary.
 
\subsubsection{Confidence Bits}
As shown in Fig.~\ref{fig:src}, the confidence head applies a
linear projection $W^C\in\mathbb R^{b_c\times d}$, followed by a
sigmoid and element-wise binary quantisation:
\begin{align}
\mathbf{u} &= \sigma(W^C h)\in(0,1)^{b_c},\\
c_k &= \mathbbm{1}\!\left[u_k\geq\tfrac12\right],
\qquad k=1,\ldots,b_c,
\end{align}
yielding $\mathbf{c}=(c_1,\ldots,c_{b_c})\in\{0,1\}^{b_c}$.
These bits \CRev{represent transmitter-side confidence in the SRC design. The simulation budgets three bits for eight levels. Calibration applies to the decoder output and gives no separate guarantee for these bits.}

\subsubsection{Entropy-Adaptive Bit Budget}
\label{sec:bit_budget}
At deployment, the SRC payload consists of discrete semantic and rationale tokens together with confidence bits. \CRev{For the token distributions in~\eqref{eq:sem_tokens} and~\eqref{eq:rat_tokens}, the entropy-based reference budget is}
\begin{equation}
  B(\mathbf{z})
  =
  \sum_{i=1}^{n_s}H(\boldsymbol{\pi}^S_i)
  +
  \sum_{j=1}^{n_r}H(\boldsymbol{\pi}^R_j)
  +
  b_c,
  ~
  B(\mathbf{z})\leq B_{\max},
  \label{eq:bit_budget}
\end{equation}
where $H(\boldsymbol{\pi})=-\sum_v\pi_v\log_2\pi_v$ is the Shannon
entropy in bits and $B_{\max}\in\mathbb{R}_+$ is the maximum allowable budget.
\CRev{Our implementation replaces each semantic entropy $H(\boldsymbol{\pi}^S_i)$ in~\eqref{eq:bit_budget} with $g_i\log_2 V_S$, retaining the rationale entropy. The semantic gates $g_i$ are soft during training and binary at evaluation.} The resulting $B(\mathbf{z})$ links SRC tokenization to the physical layer through $R_{\mathrm{eff}}$ and the feasibility constraints in Sec.~\ref{sec:phy_feasibility}.

\subsection{Physical-Layer Feasibility}
\label{sec:phy_feasibility}
 
Given the SRC bit budget $B(\mathbf{z})$, coding rate $c_r$, and
modulation order $m_b$, the number of modulation symbols required
to transmit the coded SRC payload is $N_{\mathrm{sym}}(\mathbf{z},\psi)=\lceil B(\mathbf{z})/(c_r m_b)\rceil$, and the effective coded transmission cost is
\begin{equation}
  R_{\mathrm{eff}}(\mathbf{z},c_r)
  =
  \frac{B(\mathbf{z})}{c_r}.
  \label{eq:rate}
\end{equation}
The physical-layer constraints on $\psi=(c_r,m_b,P_w)$,
consistent with standard link-adaptation and finite-blocklength
models~\cite{3gpp38214,polyanskiy2010finite}, are
\begin{subequations}
\label{eq:phy_constraints}
\begin{align}
  &0\leq P_w\leq P_{\max},\quad c_r\in\mathcal{C},\quad m_b\in\mathcal{M},
  \label{eq:power}\\
  &
   \widehat{\ell}(\mathbf{z},\psi) \leq\tau_{\max}, \quad
   \widehat{\mathrm{BLER}}(\mathbf{z},\psi,\mathbf{H}) \leq\epsilon_{\mathrm{tgt}},
  \label{eq:bler}
\end{align}
\end{subequations}
The latency estimator is
\begin{equation}
  \widehat{\ell}(\mathbf{z},\psi)
  =
  T_{\mathrm{sym}}(W_{\mathrm{bw}})
  \cdot
  N_{\mathrm{sym}}(\mathbf{z},\psi),
  \label{eq:latency_model}
\end{equation}
where $W_{\mathrm{bw}}$ is the available bandwidth, $T_{\mathrm{sym}}(W_{\mathrm{bw}})\in\mathbb{R}_+$ is the
effective symbol duration abstracting numerology, pilot overhead,
and scheduling granularity. The BLER estimator $\widehat{\mathrm{BLER}}(\cdot)$ maps $(B(\mathbf{z}),c_r,m_b,P_w,\mathbf{H})$ to the estimated block error probability and can be obtained from link-level simulation or a differentiable surrogate. For a given $(\mathbf{z},\mathbf{H})$, the feasible resource set is
\begin{equation}
  \Psi(\mathbf{z},\mathbf{H})
  =
  \bigl\{
    \psi\in\mathcal{C}\times\mathcal{M}\times[0,P_{\max}]
    :
    \eqref{eq:bler}\text{ hold}
  \bigr\},
  \label{eq:feasible_set}
\end{equation}
and $\mathbf{z}$ is physically deliverable if and only if
$\Psi(\mathbf{z},\mathbf{H})\neq\emptyset$.

\subsection{FM-Assisted Decoding and Conformal Reliability}
\label{sec:conformal}

Successful payload recovery does not by itself guarantee reliable task
inference: even when $\hat{\mathbf{z}}$ is correctly decoded, the
FM-assisted receiver may be poorly calibrated under semantic ambiguity,
insufficient evidence, or residual channel distortion, and the softmax
values in $\mathbf{p}$ need not be calibrated probabilities.
\OurAlg{} therefore applies split conformal prediction as a
post-decoding, output-level calibration layer complementary to the
physical-layer BLER constraint, as depicted in Fig.~\ref{fig:system}.

Let $\mathcal{D}_{\mathrm{cal}}=
\{(X_i,q_i,y_i,\mathbf{H}_i)\}_{i=1}^{n_{\mathrm{cal}}}$ be a
calibration set disjoint from the training data, obtained by splitting
the labeled task dataset and sampling channels from
$\mathcal{D}_{\mathrm{ch}}$. Processing each sample through the full
\OurAlg{} pipeline yields scores $\mathbf{p}_i$ and nonconformity
scores $a_i = 1 - p_{i,y_i},$
where $p_{i,y_i}$ is the predicted probability of the reference label.
For a target miscoverage level $\alpha\in(0,1)$, let $\hat q_\alpha$ be
the standard finite-sample split-conformal quantile of
$\{a_i\}_{i=1}^{n_{\mathrm{cal}}}$ at level
$\lceil(n_{\mathrm{cal}}+1)(1-\alpha)\rceil / n_{\mathrm{cal}}$. The
receiver returns the prediction set
\begin{equation}
  \Gamma_\alpha(\hat{\mathbf{z}},q,S_{\mathrm{FM}})
  =
  \bigl\{ y'\in\mathcal{Y} : 1-p_{y'}\leq\hat{q}_\alpha \bigr\},
  \label{eq:pred_set}
\end{equation}
which, under exchangeability, satisfies the marginal coverage guarantee
\begin{equation}
  \mathbb{P}\bigl[
    y\in\Gamma_\alpha(\hat{\mathbf{z}},q,S_{\mathrm{FM}})
  \bigr]
  \geq
  1-\alpha.
  \label{eq:coverage}
\end{equation}
Guarantee~\eqref{eq:coverage} acts at the inference layer,
complementary to the communication-layer BLER
constraint~\eqref{eq:bler}. \CRev{Coverage is marginal over calibration and test samples. A change in the channel distribution can break exchangeability.}

\subsubsection*{Coverage-shaping training regularizer}
To make the learned outputs more amenable to conformal calibration, we
instantiate the reliability regularizer of~\eqref{eq:system_obj} as
\begin{equation}
    \mathcal{L}_{\mathrm{cov}}(\theta,\phi)
    =
    \eta_{\mathrm{cov}}
    \mathbb{E}_{\mathcal{D}}
    \big[
    [\gamma_{\mathrm{cov}}-p_y]_{+}
    \big],
  \label{eq:cov_loss}
\end{equation}
where $[a]_+=\max(a,0)$, $\eta_{\mathrm{cov}}>0$ is the regularization
weight, and $\gamma_{\mathrm{cov}}\in(0,1)$ is a target confidence
margin. \CRev{After warm-up,~\eqref{eq:sample_loss} uses the per-sample contribution to~\eqref{eq:cov_loss}.} Penalizing low probability on the correct label tends to reduce
post-calibration set sizes in~\eqref{eq:pred_set}. The coverage-shaping
loss \CRev{encourages the decoder to assign greater probability to the correct outcome. The subsequent split-conformal step provides the finite-sample}
guarantee~\eqref{eq:coverage}.

\subsection{Bilevel Optimization Formulation}
\label{sec:bilevel}

The resource vector $\psi=(c_r,m_b,P_w)$ is an instantaneous link-adaptation decision. Hence,
\eqref{eq:system_problem} couples slow semantic variables $(\theta,\phi)$, trained over the data distribution, with fast wireless-control variables chosen for each payload--channel pair $(\mathbf{z},\mathbf{H})$. We therefore adopt a bilevel formulation that separates the two, with the upper level learning compact SRC evidence
and the lower level selecting feasible resources under the realized channel.\looseness=-1\relax


\subsubsection{Lower-Level Link Adaptation ($\mathcal{P}_\ell$)}
The feasibility constraints determine whether a resource allocation can deliver a given SRC payload under the current channel, but multiple feasible allocations may exist. To select among them, we define a link utility that rewards reliable and timely delivery while penalizing transmit power:
\begin{equation}
    U_{\mathrm{link}}(\psi;\mathbf{z},\mathbf{H})
    =
    \frac{
    1-\widehat{\mathrm{BLER}}(\mathbf{z},\psi,\mathbf{H})
    }{
    \widehat{\ell}(\mathbf{z},\psi)
    }
    -
    \rho_P P_w,
    \label{eq:link_utility}
\end{equation}
where $\rho_P\geq 0$ controls the power-efficiency penalty.
For a given payload $\mathbf{z}\in\mathcal{Z}$ and channel state
$\mathbf{H}\in\mathcal{H}$, the lower level selects a resource
allocation from the feasible set $\Psi(\mathbf{z},\mathbf{H})$
defined in~\eqref{eq:feasible_set}:
\begin{subequations}
\label{eq:lower}
\begin{align}
  \psi^*(\mathbf{z},\mathbf{H})
  \;\in\;
  \argmax_{\psi\in\Psi(\mathbf{z},\mathbf{H})}
  &\;U_{\mathrm{link}}(\psi;\mathbf{z},\mathbf{H}),
  \label{eq:lower_obj}
\end{align}
\end{subequations}
The link-adaptation policy induced by the lower level satisfies
$\pi^*(\mathbf{z},\mathbf{H})=\psi^*(\mathbf{z},\mathbf{H})$.

\subsubsection{Upper-Level Semantic Learning ($\mathcal{P}_u$)}

Given the lower-level response $\psi^*$,
the recovered payload $\hat{\mathbf{z}}$, and the decoder output
$(\hat{y},\mathbf{p})$, the upper-level problem is
\begin{subequations}
\label{eq:infercom}
\begin{align}
  \min_{\theta,\phi}\;&
  \mathbb{E}_{\mathcal{D}}
  \!\left[
    \mathcal{L}_{\mathrm{task}}(\mathbf{p},y)
    +\lambda\,R_{\mathrm{eff}}(\mathbf{z},c_r^*)
    +\mathcal{L}_{\mathrm{cov}}(\theta,\phi)
  \right]
  \label{eq:upper_obj}\\
  \mathrm{s.t.}\;&
  \mathbf{z}=f_\theta(X,q),\quad
  \hat{\mathbf{z}}=\mathrm{Ch}_{\psi^*}(\mathbf{z};\mathbf{H}),
  \nonumber\\
  &
 (\hat y,\mathbf p)=g_\phi(\hat{\mathbf z},q,S_{\mathrm{FM}}).
  \nonumber\\
  &\psi^*(\mathbf{z},\mathbf{H})
   \in
   \argmax_{\psi\in\Psi(\mathbf{z},\mathbf{H})}
   U_{\mathrm{link}}(\psi;\mathbf{z},\mathbf{H}),
  \label{eq:lower_constraint}
\end{align}
\end{subequations}
where $c_r^*$ is the coding rate contained in $\psi^*$.
The upper objective~\eqref{eq:upper_obj} balances three goals: (1) $\mathcal{L}_{\mathrm{task}}$ encourages the recovered payload to
retain the evidence needed for FM-assisted inference; (2)
$\lambda R_{\mathrm{eff}}$ penalizes excessive coded transmission
overhead, so the learned SRC payload remains compact; and (3)
$\mathcal{L}_{\mathrm{cov}}$ encourages calibration-compatible
predictions, which supports the output-level reliability layer.
The lower-level constraint~\eqref{eq:lower_constraint} then exposes the encoder to the physical-layer response induced by its own payload as the payload size directly affects latency and BLER under the realized channel. Therefore, the physical-layer constraints are enforced through the feasible set in~\eqref{eq:phy_constraints} in the
lower-level problem.

\begin{algorithm}[t]
\small
\caption{\OurAlg{} Training Procedure}
\label{alg:infercom}
\begin{algorithmic}[1]
\Require Dataset $\mathcal{D}$; encoder $f_{\theta}$; decoder $g_{\phi}$;
frozen FM prior extractor $K_{\mathrm{FM}}$; initial resource vector $\psi_0$;
inner steps $T$; learning rates $\eta_l,\eta_u$; warm-up epochs $W_{\mathrm{wu}}$.

\For{$e=1,\ldots,N_{\mathrm{ep}}$}
    \ForAll{minibatches $\mathcal{B}=\{(X_i,q_i,y_i,\mathbf{H}_i)\}_{i=1}^{B}\sim\mathcal{D}$}
        \For{$i=1,\ldots,B$}
            \State $S_{\mathrm{FM},i}\gets K_{\mathrm{FM}}(q_i,\mathcal{K}_i)$
            \Comment{FM prior}
            \State $\mathbf{z}_i\gets f_{\theta}(X_i,q_i)$
            \Comment{SRC payload}

            \If{$e\leq W_{\mathrm{wu}}$} $\psi_i^{*}\gets\psi_0$
            \Else
                \State Solving $\psi_i^{*}$
                using Eq.~\eqref{eq:inner_update}
            \EndIf

            \State $\hat{\mathbf{z}}_i\gets
            \mathrm{Ch}_{\psi_i^{*}}(\mathbf{z}_i;\mathbf{H}_i)$
            \State $(\hat{y}_i,\mathbf{p}_i)\gets
            g_{\phi}(\hat{\mathbf{z}}_i,q_i,S_{\mathrm{FM},i})$
            \State Compute $\mathcal{L}_i$ using~\eqref{eq:sample_loss}
        \EndFor

        \State Update $(\theta,\phi)$ using~\eqref{eq:upper_update}
    \EndFor
\EndFor
\end{algorithmic}
\end{algorithm}

\section{Algorithm Design and Theoretical Analysis}
\subsection{Unrolled Bilevel Training}
\label{sec:unrolled_training}

Solving the lower-level problem~\eqref{eq:lower} exactly for every training sample is computationally prohibitive.
We instead approximate the lower-level response via $T$ steps of
truncated unrolled optimization~\cite{domke2012generic}, which
preserves the differentiable dependency between the SRC payload,
the channel state, and the selected resource vector, enabling
gradient flow from the upper-level objective through the
lower-level response. The full training procedure is summarized in Algorithm~\ref{alg:infercom}. To enable gradient-based inner-loop updates, we introduce a differentiable feasibility penalty for the physical-layer constraints.
Let $\mu_1,\mu_2,\mu_3>0$ be penalty coefficients; the penalty is
\begin{align}
  \mathcal{P}_{\mathrm{feas}}(\psi;\mathbf{z},\mathbf{H})
  =\;&
  \mu_1[P_w-P_{\max}]_+
  +\mu_2\bigl[\widehat{\ell}(\mathbf{z},\psi)-\tau_{\max}\bigr]_+ \nonumber\\
  &+\mu_3\bigl[\widehat{\mathrm{BLER}}(\mathbf{z},\psi,\mathbf{H})
          -\epsilon_{\mathrm{tgt}}\bigr]_+, \label{eq:feas_penalty}
\end{align}
where $[a]_+=\max(a,0)$.
Starting from an initial resource vector $\psi^{(0)}=\psi_0$, each
inner step updates $\psi$ by ascending $U_{\mathrm{link}}$ while
penalizing constraint violations:
\begin{align}
  &\psi^{(t+1)}=   \label{eq:inner_update}\\
  &
  \Pi_\Omega\!\Bigl[
    \psi^{(t)}
    +\eta_l\nabla_\psi U_{\mathrm{link}}(\psi^{(t)};\mathbf{z},\mathbf{H})
    -\eta_l\nabla_\psi\mathcal{P}_{\mathrm{feas}}
    (\psi^{(t)};\mathbf{z},\mathbf{H})
  \Bigr], \nonumber
\end{align}
for $t=0,\ldots,T-1$, where $\eta_l>0$ is the inner learning rate
and $\Pi_\Omega(\cdot)$ projects onto the valid resource domain
(e.g., $c_r\in(0,1]$, $P_w\in[0,P_{\max}]$).
The discrete modulation order $m_b\in\mathcal{M}$ is relaxed to a continuous variable during training and rounded to the nearest element of $\mathcal{M}$ at inference,
with the rounded $\psi^*$ re-checked against~\eqref{eq:phy_constraints}. \CRev{Finite penalties and rounding do not guarantee feasibility for every transmission.}
After $T$ inner steps, the approximate lower-level response is
$\psi^*\approx\psi^{(T)}$. The sample-level training objective is
\begin{align}
  \mathcal{L}_i   &=
  \mathcal{L}_{\mathrm{task}}(\mathbf{p}_i,y_i)  \label{eq:sample_loss}\\
  &+\lambda R_{\mathrm{eff}}(\mathbf{z}_i,c_{r,i}^*)
  +\mathbbm{1}_{[e>W_{\mathrm{wu}}]}\,
   \eta_{\mathrm{cov}}
   [\gamma_{\mathrm{cov}}-p_{i,y_i}]_+, \nonumber
\end{align}
where $e$ is the current training epoch, $W_{\mathrm{wu}}\in
\mathbb{Z}_+$ is a warm-up epoch after which the coverage term is
activated, $c_{r,i}^*$ is the coding rate in $\psi_i^*$, and
$p_{i,y_i}$ is the predicted probability for the reference outcome
$y_i$.
The upper-level parameters are updated by back-propagating through
the unrolled inner steps:
\begin{equation}
  (\theta,\phi)
  \leftarrow
  (\theta,\phi)
  -\eta_u\,\nabla_{\theta,\phi}
  \frac{1}{B}\sum\nolimits_{i=1}^{B}\mathcal{L}_i,
  \label{eq:upper_update}
\end{equation}
where $\eta_u>0$ is the learning rate and $B$ is the
minibatch size.

%% file: sections_infocom_cameraready/theoretical_analysis_short.tex
\subsection{Theoretical Analysis}
\label{sec:theory}
We formalize three design principles of \OurAlg.
Lemma~\ref{lem:fano} \CRev{applies conditional Fano's inequality to} the SRC payload rate needed to resolve the residual task uncertainty left by the receiver-side FM context. Theorem~\ref{thm:bilevel} characterizes the task--resource gradient tension under fixed-resource scalarization and establishes weak outage dominance of channel-adaptive policies over fixed allocations. Corollary~\ref{cor:ceiling} gives
a finite outage-constrained payload ceiling for fixed policies and a strict adaptive advantage under favorable-channel conditions. Together these motivate the bilevel
decomposition of Sec.~\ref{sec:bilevel} as a structured separation of slow semantic learning from fast link adaptation.\looseness=-1\relax

\subsubsection*{Preliminaries}
Let $\Psi_0=\mathcal{C}\times\mathcal{M}\times[0,P_{\max}]$ and define
the channel-adaptive and flat policy classes
\begin{align}
\Pi_{\mathrm{ad}} &\triangleq \{\pi : \mathcal{Z}\times
\mathcal{H} \to \Psi_0 \;\text{measurable}\}, \\
\Pi_{\mathrm{flat}} &\triangleq \{\pi \in \Pi_{\mathrm{ad}} :
\pi(z,\mathbf{H}) \equiv \psi^\flat,\; \psi^\flat \in \Psi_0\}.
\end{align}
For any payload $z$ with $B(z)=B$, define
$
\eta(\pi,B)\triangleq
\Pr_{\mathbf{H}}\!\left[
\pi(z,\mathbf{H})\notin\Psi_B(z,\mathbf{H})
\right],
$
where $\Psi_B(z,\mathbf H)$ denotes the set in
\eqref{eq:feasible_set} evaluated at $B(z)=B$. We write
$\eta_{\mathrm{ad}}(B)\triangleq
\inf_{\pi\in\Pi_{\mathrm{ad}}}\eta(\pi,B)$
and
$g(B)\triangleq
\inf_{\pi\in\Pi_{\mathrm{flat}}}\eta(\pi,B)$.

\subsubsection*{Assumptions} We establish the following assumptions.
\begin{itemize}[leftmargin=2em]
\item[\textbf{(A1)}] The BLER surrogate satisfies
$\widehat{\mathrm{BLER}}(z,\psi,\mathbf{H}) =
b\bigl(B(z),\psi,\mathbf{H}\bigr)$, with $b$ continuously
differentiable, $\partial b / \partial B > 0$, and
$\Pr_{\mathbf{H}}[b(B,\psi,\mathbf{H}) = \epsilon_{\mathrm{tgt}}]=0$;
$R_{\mathrm{eff}} = B(z)/c_r$; and $\lambda > 0$.

\item[\textbf{(A2)}] The gradient-alignment condition
$\langle \nabla_\theta p_y, \nabla_\theta B(z) \rangle > 0$ holds
on a positive-measure subset of $\mathcal{D}_{\mathrm{task}}$, and is
verifiable from training dynamics.

\item[\textbf{(A3)}] 

Fix an allowable outage level $\eta_{\max}\in(0,1)$.
For every $\psi\in\Psi_0$,
$
\Pr_H\!\left[
b(B,\psi,H)>\epsilon_{\mathrm{tgt}}
\right]
\longrightarrow 1
\text{ as } B\to\infty.
$
Moreover, for every fixed allocation $\psi^\flat\in\Psi_0$, there exist a budget $\bar B>0$ and a measurable adaptive allocation $\psi^*:\mathcal H\to\Psi_0$ such that
\begin{align}
\Pr_H\!\left[
b(\bar B,\psi^*(H),H)>\epsilon_{\mathrm{tgt}}
\right]
&\leq \eta_{\max},
\label{eq:adaptive_feasible_outage}\\
\Pr_H\!\left[
b(\bar B,\psi^\flat,H)>\epsilon_{\mathrm{tgt}}
\right]
&> \eta_{\max}.
\label{eq:flat_infeasible_outage}
\end{align}
\end{itemize}

\noindent\emph{Remark.} (A1) reflects the standard payload--BLER
monotonicity of finite-blocklength models, while (A2) is a verifiable
learning-dynamics condition identifying the samples for which
additional semantic evidence improves confidence in the reference
label. The first part of (A3) is a finite-capacity condition: under any fixed
resource allocation, sufficiently large payloads violate the BLER target
with probability approaching one \cite{polyanskiy2010finite}; the second part captures channel variation that can be exploited through link adaptation~\cite{3gpp38214}.

\begin{lemma}[Task-Error Converse for Coded Semantic Payloads]
\label{lem:fano}
Let $C=(S_{\mathrm{FM}},q)$, and let $Z$ be represented by a uniquely decodable binary code with expected length $R=\mathbb E[\ell(Z)]$. Let $\widehat Y$ be an estimate of $Y\in\mathcal Y$ formed from $(Z,C)$, with error probability $\bar\epsilon=\Pr[\widehat Y\neq Y]$. Then
\begin{align}
R \geq H(Y \mid S_{\mathrm{FM}}, q) - \delta(\bar\epsilon),
~\delta(\bar\epsilon) \triangleq h_2(\bar\epsilon) +
\bar\epsilon \log_2(|\mathcal{Y}|-1),
\label{eq:fano_main}
\end{align}
where $h_2$ is the binary entropy function. For lossless inference
($\bar\epsilon = 0$), $R \ge H(Y \mid S_{\mathrm{FM}}, q)$.
\end{lemma}


\noindent\emph{Remark.} 
The bound shows that the SRC payload must resolve the residual task uncertainty left by $(S_{\mathrm{FM}},q)$. Since $S_{\mathrm{FM}}=K_{\mathrm{FM}}(q,\mathcal K)$ is a deterministic representation of $(q,\mathcal K)$, \begin{align}
H(Y\mid q,\mathcal K)
\leq
H(Y\mid q,S_{\mathrm{FM}})
\leq
H(Y\mid q).
\end{align}
Thus, an informative FM prior can reduce the residual uncertainty
relative to the prompt-only case.
The proof is given in Appendix~\ref{app:proof_fano}.


\begin{theorem}
\label{thm:bilevel}
Under (A1) and (A2), the following hold.

\emph{(a) Task--resource gradient tension.} For any fixed resource
vector $\psi^\flat$,
\begin{align}
\Bigl\langle \nabla_\theta \mathcal{L}_{\mathrm{task}},\;
\nabla_\theta\bigl[\lambda R_{\mathrm{eff}} +
\mu\,\widehat{\mathrm{BLER}}\bigr] \Bigr\rangle < 0
\label{eq:conflict}
\end{align}
on every evidence-dependent sample satisfying (A2), for all $\mu\geq0$.

\emph{(b) Weak outage dominance.} $\Pi_{\mathrm{flat}}
\subseteq \Pi_{\mathrm{ad}}$; hence $\eta_{\mathrm{ad}}(B) \le g(B)$
for every $B$.
\end{theorem}

\noindent\emph{Remark.}
Part~(a) identifies a local task--resource tension under fixed-resource scalarization: on samples satisfying (A2), the task gradient and the combined rate--BLER gradient are strictly anti-aligned through $\nabla_\theta B(z)$ for every $\mu\geq0$. Part~(b) follows from
$\Pi_{\mathrm{flat}}\subseteq\Pi_{\mathrm{ad}}$ and compares channel-adaptive policies with the restricted class of fixed allocations. \CRev{This comparison does not rank bilevel and joint training.} The bilevel formulation provides a principled separation of semantic learning and per-realization link adaptation, while
Corollary~\ref{cor:ceiling} gives the corresponding outage-constrained budget advantage under (A3). The proof is given in
Appendix~\ref{app:proof_bilevel}.

\begin{corollary}[Outage-Constrained Budget Ceiling]
\label{cor:ceiling}
Suppose (A1) and (A3) hold. For any fixed
$\psi^\flat\in\Psi_0$, define
\begin{align}
B_\eta^\flat(\psi^\flat)
\triangleq
\sup\left\{
B\geq0:
\Pr_{\mathbf H}\!\left[
b(B,\psi^\flat,\mathbf H)>\epsilon_{\mathrm{tgt}}
\right]
\leq\eta_{\max}
\right\}.
\label{eq:flat_budget_ceiling}
\end{align}
Then:
\begin{enumerate}
\item
$B_\eta^\flat(\psi^\flat)<\infty$;
\item
any payload satisfying the outage constraint under $\psi^\flat$ must obey
$B(z)\leq B_\eta^\flat(\psi^\flat);$
\item
for every fixed allocation
$\psi^\flat\in\Psi_0$, there exist a measurable adaptive allocation
$\psi^*:\mathcal H\to\Psi_0$ and a budget
$\bar B>B_\eta^\flat(\psi^\flat)$ such that
$
\Pr_{\mathbf H}\!\left[
b\!\left(\bar B,\psi^*(\mathbf H),\mathbf H\right)
>
\epsilon_{\mathrm{tgt}}
\right]
\leq\eta_{\max}.
$
\end{enumerate}
\end{corollary}

\noindent\emph{Remark.}
The capacity-limit condition yields a finite outage-constrained ceiling for every fixed
allocation. The channel-variation condition guarantees a budget at which channel adaptation satisfies the outage requirement while the
fixed allocation does not. Hence, adaptation can support a strictly larger payload budget under (A3). This provides the physical basis for separating semantic learning and per-realization link adaptation. The proof is given in Appendix~\ref{app:proof_ceiling}.

%% file: sections_infocom_cameraready/experiments_v3.tex
\section{Numerical Evaluation}
\label{sec:experiment}

\subsection{Experimental Setup}
\label{sec:experimental_setup}

\subsubsection{Tasks and datasets}
We evaluate \OurAlg{} on three tasks with different semantic structures. \emph{VQA} is a 30-class closed-set task derived from VQAv2 using SigLIP2 ViT-B/16 image--text embeddings~\cite{siglip2} over 8{,}000 validation samples; its $35.8\%$ linear-probe accuracy \CRev{serves as the FM reference}. \emph{V2X} is a 10-class
obstacle-detection task over nuScenes-style CenterPoint kinematic features, for latency-sensitive vehicular perception. \emph{CWRU} is a 4-class bearing-fault diagnosis task on 64-bin FFT spectra, testing the
encoder outside the visual modality of the receiver prior. \emph{CWRU-Hard}, a cross-load variant of \emph{CWRU},  evaluates at 1650\,RPM outside the training jitter range, creating a prior--task mismatch.

\subsubsection{Channel and training configuration}
\leavevmode\CRev{We simulate} Rayleigh fading over 64 subcarriers with AWGN. 
Models are trained at 10\,dB and evaluated over $[0,30]$\,dB. The lower level allocates
$\boldsymbol{\psi}=(c_r,m_b,P_w)$ under $\epsilon_{\mathrm{tgt}}=10^{-3}$
and $P_{\max}=1.0$. The encoder uses vocabulary size $V=256$, embedding
dimension $d=64$, and $T=5$ unrolled lower-level steps. We train with AdamW,
batch size 128, learning rates $\eta_u=3\!\times\!10^{-4}$ and
$\eta_l=5\!\times\!10^{-4}$, and conformal level $\alpha=0.10$. Results are
reported as mean $\pm$ standard deviation over 3 random seeds.

\subsubsection{Baselines}
We compare with JPEG2000+LDPC, DeepJSCC~\cite{deepJSCC},
MaskedVQSC~\cite{maskvqsc}, UDeepSC~\cite{Zhang2022AUM}, and FullFeatureTx.
Since these operate at different payload sizes, they cannot separate the
effect of \OurAlg{}'s architecture from that of its compact budget. We
therefore add \emph{SameBudget-MLP}, an MLP encoder--decoder \CRev{with a nominal 12-bit budget (two six-bit scalars)} but without the FM prior, the SRC structure, the
bilevel resource allocation, or the conformal layer.

\subsubsection{Metrics}
Our primary metric is task utility per \CRev{estimated payload} bit,
$
    \mathrm{TUB}
    =
    \mathrm{Accuracy}/\mathbb{E}[b_{\mathrm{eff}}].
$
\CRev{For \OurAlg{} in Tables~\ref{tab:main} and~\ref{tab:ablation}, substituting the gated budget into~\eqref{eq:rate} gives the estimated cost per sample}
\[
  \CRev{b_{\mathrm{eff}}=\Bigl(8k+\sum_{j=1}^{n_r}H(\boldsymbol{\pi}^R_j)+3\Bigr)/c_r.}
\]
\CRev{Here $k$ counts semantic units with gate scores of at least $0.5$. If none qualify, we keep the highest-scoring unit ($k=1$). With $V_S=256$ and eight confidence levels, the minimum is $8+3=11$ bits before rationale entropy and coding overhead. At 10\,dB, the VQA and V2X means are $11.034$ and $11.062$ bits. Both round to $11$. We compute TUB per seed using unrounded means, then average over seeds. The channel simulator perturbs a continuous embedding that includes the encoder's feature residual. No bitstream is serialized. Estimates exclude framing and signaling. Baselines use nominal budgets.}
For output-level reliability, we report empirical conformal coverage
$
    \widehat{\mathrm{Cov}}
    =
    \frac{1}{N_{\mathrm{test}}}
    \sum_{i=1}^{N_{\mathrm{test}}}
    \mathbbm{1}[y_i\in\Gamma_{\alpha,i}]
$
against the $90\%$ target, together with the mean prediction-set size
$\mathbb{E}[|\Gamma_\alpha|]$. 

\begin{table*}[t]
\centering
\footnotesize
\setlength{\tabcolsep}{3.5pt}
\renewcommand{\arraystretch}{1.05}
\caption{Performance at SNR\,=\,10\,dB (TUB: $\times10^{-3}$). Best value per task in bold.}
\label{tab:main}
\begin{tabular}{l ccc ccc ccc ccc}
\toprule
& \multicolumn{3}{c}{\textbf{VQA} (30-class)}
& \multicolumn{3}{c}{\textbf{V2X} (10-class)}
& \multicolumn{3}{c}{\textbf{CWRU} (4-class)}
& \multicolumn{3}{c}{\textbf{CWRU-Hard} (cross-load)} \\
\cmidrule(lr){2-4}\cmidrule(lr){5-7}\cmidrule(lr){8-10}\cmidrule(lr){11-13}
Method & Acc\,(\%) & Est. bits & TUB
       & Acc\,(\%) & Est. bits & TUB
       & Acc\,(\%) & Est. bits & TUB
       & Acc\,(\%) & Est. bits & TUB \\
\midrule
\textbf{\OurAlg (ours)}
  & $\mathbf{40.0\pm0.3}$ & 11 & $\mathbf{36.23}$
  & $\mathbf{88.7\pm1.5}$ & 11 & $\mathbf{80.15}$
  & $\mathbf{99.7\pm0.2}$ & 11 & $\mathbf{90.64}$
  & $53.9\pm3.9$ & 14 & $\mathbf{38.50}$ \\
SameBudget-MLP
  & $31.1\pm0.7$ & 12 & $25.88$
  & $73.0\pm7.1$ & 12 & $60.85$
  & $99.5\pm0.2$ & 12 & $82.92$
  & $45.7\pm4.7$ & 12 & $38.08$ \\
\midrule
DeepJSCC~\cite{deepJSCC}
  & $33.7\pm0.6$ & 128 & $2.64$
  & $81.5\pm0.3$ & 128 & $6.37$
  & $99.4\pm0.2$ & 128 & $7.77$
  & $\mathbf{58.6\pm2.8}$ & 128 & $4.58$ \\
MaskedVQSC~\cite{maskvqsc}
  & $30.4\pm3.0$ & 80 & $3.80$
  & $40.9\pm3.6$ & 40 & $10.23$
  & $99.1\pm0.6$ & 64 & $15.48$
  & $32.0\pm4.9$ & 64 & $5.00$ \\
UDeepSC~\cite{Zhang2022AUM}
  & $28.9\pm1.1$ & 40 & $7.23$
  & $26.3\pm5.1$ & 16 & $16.42$
  & $71.5\pm8.6$ & 32 & $22.36$
  & $28.5\pm1.9$ & 32 & $8.90$ \\
JPEG2000+LDPC
  & $33.3\pm1.1$ & 3072 & $0.11$
  & $35.7\pm0.8$ & 128 & $2.79$
  & $57.6\pm0.8$ & 256 & $2.25$
  & $41.4\pm1.1$ & 1024 & $0.40$ \\
FullFeatureTx
  & $31.8\pm0.5$ & 24576 & $0.01$
  & $71.3\pm0.5$ & 288 & $2.48$
  & $99.6\pm0.1$ & 2048 & $0.49$
  & $56.9\pm1.5$ & 8192 & $0.07$ \\
\bottomrule
\end{tabular}
\end{table*}

\begin{figure}[t]
  \centering
  \includegraphics[width=\linewidth]{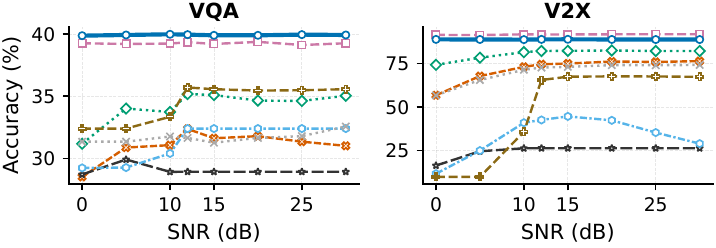}\\[1pt]
  \includegraphics[width=\linewidth]{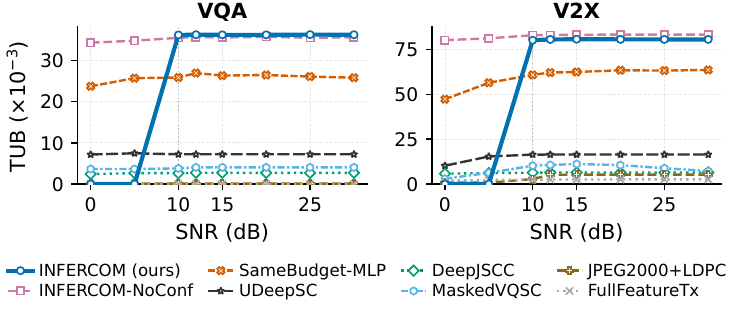}
  \caption{Accuracy (top) and feasibility-gated TUB (bottom) versus SNR. TUB is
  \CRev{zero if estimated BLER exceeds the target.}}
  \label{fig:main}
\end{figure}

\begin{table}[t]
\centering
\footnotesize
\setlength{\tabcolsep}{3.6pt}
\renewcommand{\arraystretch}{1.05}
\caption{Component ablation on VQA at 10\,dB 
\CRev{(TUB $\times10^{-3}$)}.
}
\label{tab:ablation}
\begin{tabular}{lccccc}
\toprule
Variant & Acc\,(\%) & Est. Bits & TUB & $\widehat{\mathrm{Cov}}$ & $|\Gamma|$ \\
\midrule
\textbf{\OurAlg (full)}
  & $\mathbf{40.0\pm0.3}$ & 11 & $\mathbf{36.23}$ & $\mathbf{0.90}$ & $\mathbf{4.5}$ \\
w/o Coverage-shaping loss
  & $39.2\pm0.6$ & 11 & $35.52$ & $0.89$ & $9.0$ \\
w/o Bilevel (flat joint)
  & $38.5\pm0.7$ & 227 & $1.70$ & -- & -- \\
w/o All (\CRev{12 bits})
  & $31.1\pm0.7$ & 12 & $25.88$ & -- & -- \\
\bottomrule
\end{tabular}
\end{table}

\begin{table}[t]
\centering
\footnotesize
\setlength{\tabcolsep}{4pt}
\renewcommand{\arraystretch}{1.0}
\caption{FM-prior qualification on V2X with LLaVA-1.5-7B\CRev{. TUB is undefined at zero bits (shown as 0.00).}}
\label{tab:llava}
\begin{tabular}{lccccccc}
\toprule
Config & Acc\,(\%) & Est. Bits & TUB ($\times10^{-3}$) \\
\midrule
A: FM-only (0-bit)

  & $66.6\pm1.4$ & $0$ & $0.00$ \\
B: $+$S tokens

  & $80.1\pm2.0$ & $147.8$ & $5.42\pm0.54$ \\ 
C: $+$R tokens

  & $80.4\pm1.8$ & $143.8$ & $\mathbf{5.59\pm0.50}$ \\ 
D: Full \OurAlg-LLaVA
  & $80.2\pm2.1$ & $144.0$ & $5.57\pm0.54$ \\ 
\bottomrule
\end{tabular}
\end{table}

\subsection{Main Results}
\label{sec:main_efficiency}
Table~\ref{tab:main} reports accuracy, \CRev{estimated} payload, and TUB at 10\,dB.
\OurAlg{} \CRev{averages about 11 estimated bits per sample} while matching or exceeding every baseline in accuracy on VQA and V2X and saturating CWRU, so that its TUB advantage over DeepJSCC reaches $13\times$, $12\times$ and
$11\times$ respectively. \CRev{The corresponding ratios over SameBudget-MLP are $1.40$, $1.32$ and $1.09$, falling to $1.01$ on CWRU-Hard.} SameBudget-MLP
loses $8.9$\,pp of accuracy on VQA and $15.7$\,pp on V2X. Moreover, on VQA and V2X
\OurAlg{} is more accurate than the uncompressed FullFeatureTx \CRev{at a lower estimated cost}. \CRev{On VQA,} \OurAlg{}
exceeds the SigLIP2 \CRev{linear-probe accuracy} of $35.8\%$ by $4.2$\,pp, consistent with the decoder-class advantage of Sec.~\ref{sec:fm_prior}.\looseness=-1\relax

On CWRU-Hard \OurAlg{}'s \CRev{mean estimated cost rises} to $14$ bits. \OurAlg{} retains an $8\times$ TUB advantage over DeepJSCC\CRev{, which achieves higher accuracy ($58.6\%$ versus $53.9\%$).}

\emph{Physical feasibility.}
\OurAlg{} and its flat-joint variant both meet the BLER target above 10\,dB
and both violate the target below 5\,dB, where none of the evaluated allocations satisfies the BLER requirement.

\subsection{Ablation Study}
\label{sec:ablation}

\subsubsection{Component ablation}
Table~\ref{tab:ablation} \CRev{reports VQA ablations. Flat joint training increases the estimated payload}
from $11$ to $227$ bits, which collapses TUB by $21\times$ even though
accuracy moves by less than two points, so flat joint training preserves similar utility at a substantially higher rate. \CRev{SameBudget-MLP} forfeits $8.9$\,pp of accuracy.
The coverage-shaping regularizer governs reliability. By penalizing low probability on the reference label, $\mathcal{L}_{\mathrm{cov}}$ concentrates the predictive distribution around the correct outcome,
which conformal calibration converts into tighter prediction sets at the same nominal coverage. Disabling $\mathcal{L}_{\mathrm{cov}}$
removes this effect: coverage falls to 0.890, short of the 90\% target, and the mean set size doubles from 4.5 to 9.0.

\subsubsection{FM prior qualification with LLaVA-1.5-7B}
\label{sec:llava_ablation}
The SigLIP2 prior operates by nearest-prototype retrieval over frozen text
embeddings, which leaves open whether the Rationale token carries information
from FM reasoning beyond what the Semantic token already encodes. We
therefore replace the prior with LLaVA-1.5-7B~\cite{liu2024llava15} on V2X, a
task for which the model has no kinematic pretraining and whose inter-class
hidden-state cosine similarity of $0.993$ confirms that the prior alone is
weakly discriminative. Each sample is rendered in natural language, LLaVA's
last-layer hidden state serves as $S_{\mathrm{FM}}$, and the R-token targets
are SigLIP2 encodings of those descriptions. The rate penalty is disabled to
isolate the components, so the numbers are not comparable with
Table~\ref{tab:main}.

Table~\ref{tab:llava} separates two effects. The S tokens lift accuracy by
$13.5$\,pp over the prior alone. \CRev{Adding rationale supervision reduces the estimated cost from $147.8$ to $143.8$ bits at similar accuracy. The full configuration gives similar accuracy and TUB. Neither this comparison nor the coverage-loss ablation in Table~\ref{tab:ablation} isolates the contribution of the confidence bits.}\looseness=-1\relax

%% file: sections_infocom_cameraready/conclusion.tex
\section{Conclusion}
We presented \OurAlg, an inference-centric semantic
communication framework that treats the receiver-side foundation model as decoder-side information and transmits only the residual evidence required for task inference. Encoding each source--prompt pair into a compact SRC payload aligns transmitted content with foundation-model reasoning and \CRev{can reduce the operational rate} in a Wyner--Ziv sense. A bilevel formulation separates slow semantic learning from per-realization link adaptation, \CRev{modeling} BLER, latency, and power as hard constraints, while split conformal prediction supplies finite-sample, output-level reliability beyond physical-layer guarantees. Across
visual question answering, vehicular perception, and industrial fault diagnosis, \OurAlg attains higher task utility per \CRev{estimated payload} bit than reconstruction- and feature-oriented baselines \CRev{at 10\,dB.} 
Our code is available at: \href{https://github.com/longtanle/infercom}{https://github.com/longtanle/infercom}.

\section*{Use of AI Disclosure}
AI tools were used to assist with language polishing, grammatical correction, and wording suggestions during manuscript preparation. All AI-assisted revisions were reviewed and verified by the authors, who are responsible for the accuracy of the manuscript.

%% file: sections_infocom_cameraready/appendix_sketch_proofs.tex
\appendix

\subsection{Proof Sketch of Lemma~\ref{lem:fano}}
\label{app:proof_fano}
The bound follows from the chain
\begin{align}
R \;\ge\; H(Z) &\;\ge\; I(Y;Z\mid C) \\
& \;\ge\; I(Y;\widehat{Y}\mid C)
\;\ge\; H(Y\mid C)-\delta(\bar\epsilon),
\label{eq:fano_chain_sketch}
\end{align}
with $C=(S_{\mathrm{FM}},q)$, whose four links we justify in turn.

The source-coding converse gives $R\ge H(Z)$ for the uniquely decodable binary code of Sec.~\ref{sec:theory}. Since
$H(Z\mid Y,C)\ge0$ and conditioning does not increase entropy,
$I(Y;Z\mid C)\le H(Z\mid C)\le H(Z)$. As $\widehat{Y}$ is a function
of $(Z,C)$ only, conditional data processing gives
$I(Y;Z\mid C)\ge I(Y;\widehat{Y}\mid C)$. Finally, conditional Fano's
inequality with $\epsilon_c=\Pr[\widehat{Y}\ne Y\mid C{=}c]$, averaged
over $C$ via Jensen's inequality on the concave $h_2$, yields
$H(Y\mid\widehat{Y},C)\le\delta(\bar\epsilon)$. Chaining the four
links gives~\eqref{eq:fano_main}; $\bar\epsilon=0$ gives $\delta(0)=0$
and the lossless floor $R\ge H(Y\mid S_{\mathrm{FM}},q)$.

\subsection{Proof Sketch of Theorem~\ref{thm:bilevel}}
\label{app:proof_bilevel}
\emph{Part (a):}
By (A1),
$\widehat{\mathrm{BLER}}=b(B(z),\psi^\flat,\mathbf H)$ and
$R_{\mathrm{eff}}=B(z)/c_r$ share the factor
$\nabla_\theta B(z)$:
$
\nabla_\theta\!\left[
\lambda R_{\mathrm{eff}}
+\mu\widehat{\mathrm{BLER}}
\right] =
\kappa\,\nabla_\theta B(z)$, with
$\kappa
=
\frac{\lambda}{c_r}
+\mu\frac{\partial b}{\partial B}
>0,
$
since $\lambda>0$, $c_r\in(0,1]$,
$\partial b/\partial B>0$, and $\mu\geq0$.

Moreover, with
$\mathcal L_{\mathrm{task}}=-\log p_y$,
$
\nabla_\theta\mathcal L_{\mathrm{task}}
=
-\frac{1}{p_y}\nabla_\theta p_y.
$
Therefore,
\begin{align}
&\left\langle
\nabla_\theta\mathcal L_{\mathrm{task}},
\nabla_\theta\!\left[
\lambda R_{\mathrm{eff}}
+\mu\widehat{\mathrm{BLER}}
\right]
\right\rangle
\nonumber\\
&\qquad=
-\frac{\kappa}{p_y}
\left\langle
\nabla_\theta p_y,
\nabla_\theta B(z)
\right\rangle
<0,
\end{align}
where the inequality follows from (A2). Since
$\kappa\geq\lambda/c_r>0$, the result holds for every
$\mu\geq0$ on each sample satisfying (A2).

\emph{Part (b):}
Every fixed policy in $\Pi_{\mathrm{flat}}$ is a measurable
$\Psi_0$-valued policy, so
$\Pi_{\mathrm{flat}}\subseteq\Pi_{\mathrm{ad}}$.
Taking the infimum of $\eta(\pi,B)$ over the larger policy class gives
$
\eta_{\mathrm{ad}}(B)\leq g(B)
$ for every $B\geq0$.





\subsection{Proof of Corollary~\ref{cor:ceiling}}
\label{app:proof_ceiling}

Fix $\psi^\flat\in\Psi_0$ and define
\begin{align}
F_{\psi^\flat}(B)
\triangleq
\Pr_H\!\left[
b(B,\psi^\flat,H)>\epsilon_{\mathrm{tgt}}
\right].
\label{eq:flat_outage_function}
\end{align}

By (A1), $b(B,\psi^\flat,\mathbf H)$ is strictly increasing and
continuous in $B$. The zero-boundary-mass condition in (A1) implies
that $F_{\psi^\flat}(B)$ is continuous and nondecreasing. Hence, the
set defining $B_\eta^\flat(\psi^\flat)$ is closed whenever nonempty.

\emph{(i) Finiteness.}
By the first part of (A3),
$F_{\psi^\flat}(B)\to1$ as $B\to\infty$.
Since $\eta_{\max}<1$, there exists a finite $B_0$ such that
$F_{\psi^\flat}(B)>\eta_{\max}$ for all $B>B_0$.
Hence the set in \eqref{eq:flat_budget_ceiling} is bounded and
$
B_\eta^\flat(\psi^\flat)<\infty.
$

\emph{(ii) Fixed-policy ceiling.}
Suppose $B(z)>B_\eta^\flat(\psi^\flat)$.
By the definition of the supremum and the monotonicity of
$F_{\psi^\flat}$,
$
F_{\psi^\flat}(B(z))>\eta_{\max}.
$
Thus the outage requirement is violated. Any compliant payload must therefore satisfy
$
B(z)\leq B_\eta^\flat(\psi^\flat).
$

\emph{(iii) Strict adaptive advantage.}
By the second part of (A3), there exist $\bar B$ and an adaptive
allocation $\psi^*(H)$ such that
\[
\Pr_H\!\left[
b(\bar B,\psi^*(H),H)>\epsilon_{\mathrm{tgt}}
\right]
\leq\eta_{\max},
\]
while
$
F_{\psi^\flat}(\bar B)>\eta_{\max}.
$
The definition of $B_\eta^\flat(\psi^\flat)$ therefore gives
$
\bar B>B_\eta^\flat(\psi^\flat),
$
which proves the claim.

%% file: sections_infocom_cameraready/references_camera_ready.bib
@ARTICLE{saad2020vision6g,
  author={Saad, Walid and Bennis, Mehdi and Chen, Mingzhe},
  journal={IEEE Network}, 
  title={A Vision of 6G Wireless Systems: Applications, Trends, Technologies, and Open Research Problems}, 
  year={2020},
  volume={34},
  number={3},
  pages={134-142},
  doi={10.1109/MNET.001.1900287}}

@misc{qin2021semantic,
      title={Semantic Communications: Principles and Challenges}, 
      author={Zhijin Qin and Xiaoming Tao and Jianhua Lu and Wen Tong and Geoffrey Ye Li},
      year={2022},
      eprint={2201.01389},
      archivePrefix={arXiv},
      primaryClass={cs.IT},
      url={https://arxiv.org/abs/2201.01389}, 
}

@article{deepSC,
  title={Deep Learning Enabled Semantic Communication Systems},
  author={Xie, Huiqiang and Qin, Zhijin and Li, Geoffrey Ye and Juang, Biing-Hwang},
  journal={IEEE Transactions on Signal Processing},
  volume={69},
  pages={2663--2675},
  year={2021},
  publisher={IEEE}
}

@article{deepJSCC,
  title={Deep Joint Source-Channel Coding for Wireless Image Transmission},
  author={Bourtsoulatze, Evripidis and Kurka, David Burth and G{\"u}nd{\"u}z, Deniz},
  journal={IEEE Transactions on Cognitive Communications and Networking},
  volume={5},
  number={3},
  pages={567--579},
  year={2019},
  publisher={IEEE}
}

@ARTICLE{deepJSCC_feedback,
  author={Kurka, David Burth and G{\"u}nd{\"u}z, Deniz},
  journal={IEEE Journal on Selected Areas in Information Theory}, 
  title={DeepJSCC-f: Deep Joint Source-Channel Coding of Images With Feedback}, 
  year={2020},
  volume={1},
  number={1},
  pages={178-193},
  doi={10.1109/JSAIT.2020.2987203}}

@INPROCEEDINGS{udeepSC,
  author={Zhang, Guangyi and Hu, Qiyu and Qin, Zhijin and Cai, Yunlong and Yu, Guanding},
  booktitle={GLOBECOM 2022 - 2022 IEEE Global Communications Conference}, 
  title={A Unified Multi-Task Semantic Communication System with Domain Adaptation}, 
  year={2022},
  volume={},
  number={},
  pages={3971-3976},
  doi={10.1109/GLOBECOM48099.2022.10000850}}

@article{bommasani2021foundation_models,
title={On the Opportunities and Risks of Foundation Models},
author={Rishi Bommasani and others},
journal={ArXiv},
year={2021},
url={https://crfm.stanford.edu/assets/report.pdf}
}

@article{wyner1976rate,
  author={A. D. Wyner and J. Ziv},
  title={The rate-distortion function for source coding with side information at the decoder},
  journal={IEEE Transactions on Information Theory},
  volume={22}, number={1}, pages={1--10}, year={1976}
}

@ARTICLE{ma2023explainable_semcom,
  author={Ma, Shuai and Qiao, Weining and Wu, Youlong and Li, Hang and Shi, Guangming and Gao, Dahua and others},
  journal={IEEE Transactions on Wireless Communications}, 
  title={Task-Oriented Explainable Semantic Communications}, 
  year={2023},
  volume={22},
  number={12},
  pages={9248-9262},
  doi={10.1109/TWC.2023.3269444}}

@ARTICLE{ofdm_deepjscc,
  author={Yang, Mingyu and Bian, Chenghong and Kim, Hun-Seok},
  journal={IEEE Transactions on Cognitive Communications and Networking}, 
  title={OFDM-Guided Deep Joint Source Channel Coding for Wireless Multipath Fading Channels}, 
  year={2022},
  volume={8},
  number={2},
  pages={584-599},
  doi={10.1109/TCCN.2022.3151935}}

@book{conformal_prediction,
  title={Algorithmic Learning in a Random World},
  author={Vovk, Vladimir and Gammerman, Alexander and Shafer, Glenn},
  year={2005},
  publisher={Springer}
}

@ARTICLE{adaptive_semcom,
  author={Dai, Jincheng and Wang, Sixian and Yang, Ke and Tan, Kailin and Qin, Xiaoqi and Si, Zhongwei and Niu, Kai and Zhang, Ping},
  journal={IEEE Journal on Selected Areas in Communications}, 
  title={Toward Adaptive Semantic Communications: Efficient Data Transmission via Online Learned Nonlinear Transform Source-Channel Coding}, 
  year={2023},
  volume={41},
  number={8},
  pages={2609-2627},
  doi={10.1109/JSAC.2023.3288246}}

@article{semcom_survey_2023,
  title={Beyond Transmitting Bits: Context, Semantics, and Task-Oriented Communications},
  author={G{\"u}nd{\"u}z, Deniz and Qin, Zhijin and Aguerri, I{\~n}aki Estella and Dhillon, Harpreet S. and Yang, Zhaohui and Yener, Aylin and Wong, Kai-Kit and Chae, Chan-Byoung},
  journal={IEEE Journal on Selected Areas in Communications},
  volume={41},
  number={1},
  pages={5--41},
  year={2023},
  publisher={IEEE}
}

@ARTICLE{JSCC_Token,
  author={Ying, Jingkai and Qin, Zhijin and Feng, Yulong and Wang, Liejun and Tao, Xiaoming},
  journal={IEEE Transactions on Wireless Communications}, 
  title={Joint Semantic-Channel Coding and Modulation for Token Communications}, 
  year={2026},
  volume={25},
  number={},
  pages={8179-8193},
  doi={10.1109/TWC.2025.3636174}}

@ARTICLE{generative_semcom_survey,
  author={Grassucci, Eleonora and Barbarossa, Sergio and Comminiello, Danilo},
  journal={IEEE Transactions on Cognitive Communications and Networking}, 
  title={Generative Semantic Communication: Diffusion Models Beyond Bit Recovery}, 
  year={2026},
  volume={12},
  number={},
  pages={8171-8185},
  doi={10.1109/TCCN.2026.3689849}}

@ARTICLE{task_oriented_semcom,
  author={Shao, Jiawei and Mao, Yuyi and Zhang, Jun},
  journal={IEEE Journal on Selected Areas in Communications}, 
  title={Learning Task-Oriented Communication for Edge Inference: An Information Bottleneck Approach}, 
  year={2022},
  volume={40},
  number={1},
  pages={197-211},
  doi={10.1109/JSAC.2021.3126087}}

@inproceedings{classification_semcom,
  author    = {Emrecan Kutay and Aylin Yener},
  title     = {Classification-Oriented Semantic Wireless Communications},
  booktitle = {Proceedings of the IEEE International Conference on Acoustics, Speech and Signal Processing (ICASSP)},
  year      = {2024}
}

@ARTICLE{wasecom,
  author={Le, Long Tan and Wanasekara, Senura Hansaja and Niu, Zerun and Tran, Nguyen H. and others},
  journal={IEEE Journal on Selected Areas in Communications}, 
  title={Distributionally Robust Wireless Semantic Communication With Large AI Models}, 
  year={2026},
  volume={44},
  number={},
  pages={3473-3489},
  doi={10.1109/JSAC.2026.3656885}}

@INPROCEEDINGS{large_ai_model_semcom,
  author={Sun, Yan and Guo, Shaoyong and Qiu, Xuesong and Chen, Jiewei and Liu, Yinqiu and others},
  booktitle={IEEE International Conference on Communications (ICC)}, 
  title={Edge Large AI Model Empowered Cognitive Multimodal Semantic Communication System}, 
  year={2025},
  doi={10.1109/ICC52391.2025.11161296}
}

@article{llm_sc_2025,
  author  = {Zhenzi Weng and Geoffrey Ye Li},
  title   = {Large Model Empowered Streaming Semantic Communications for Speech Translation},
  journal = {arXiv preprint arXiv:2501.05859},
  year    = {2025}
}

@ARTICLE{xu2024generative,
  author={Xu, Chunmei and Mashhadi, Mahdi Boloursaz and Ma, Yi and Tafazolli, Rahim and Wang, Jiangzhou},
  journal={IEEE Journal on Selected Areas in Communications}, 
  title={Generative Semantic Communications With Foundation Models: Perception-Error Analysis and Semantic-Aware Power Allocation}, 
  year={2025},
  volume={43},
  number={7},
  pages={2493-2505},
  doi={10.1109/JSAC.2025.3559120}}

@article{edge_inference_survey,
  title={Edge Intelligence: Paving the Last Mile of Artificial Intelligence with Edge Computing},
  author={Zhou, Zhi and Chen, Xu and Li, En and Zeng, Liekang and others},
  journal={Proceedings of the IEEE},
  volume={107},
  number={8},
  pages={1738--1762},
  year={2019},
  publisher={IEEE}
}

@INPROCEEDINGS{split_inference,
  author={Mohammed, Thaha and Joe-Wong, Carlee and Babbar, Rohit and Francesco, Mario Di},
  booktitle={IEEE INFOCOM 2020 - IEEE Conference on Computer Communications}, 
  title={Distributed Inference Acceleration with Adaptive DNN Partitioning and Offloading}, 
  year={2020},
  volume={},
  number={},
  pages={854-863},
  doi={10.1109/INFOCOM41043.2020.9155237}}

@INPROCEEDINGS{qllms_infocom2025,
  author={Hu, Miao and He, Qi and Wu, Di},
  booktitle={IEEE INFOCOM}, 
  title={QLLMS: Quantization-Adaptive LLM Scheduling for Partially Informed Edge Serving Systems}, 
  year={2025},
  doi={10.1109/INFOCOM55648.2025.11044591}}

@INPROCEEDINGS{timely_multitask_infocom2025,
  author={Shisher, Md Kamran Chowdhury and Piaseczny, Adam and Sun, Yin and Brinton, Christopher G.},
  booktitle={IEEE INFOCOM}, 
  title={Computation and Communication Co-Scheduling for Timely Multi-Task Inference at the Wireless Edge}, 
  year={2025},
  volume={},
  number={},
  doi={10.1109/INFOCOM55648.2025.11044625}}

@inproceedings{gumbel_softmax,
  title={Categorical Reparameterization with Gumbel-Softmax},
  author={Jang, Eric and Gu, Shixiang and Poole, Ben},
  booktitle={International Conference on Learning Representations},
  year={2017}
}

@techreport{3gpp38214,
  title        = {{5G NR; Physical layer procedures for data}},
  author       = {{3GPP}},
  institution  = {3GPP},
  type         = {Technical Specification},
  number       = {3GPP TS 38.214, V16.3.0, Release 16},
  year         = {2020}
}

@article{polyanskiy2010finite,
  author  = {Yury Polyanskiy and H. Vincent Poor and Sergio Verd{\'u}},
  title   = {Channel Coding Rate in the Finite Blocklength Regime},
  journal = {IEEE Transactions on Information Theory},
  volume  = {56},
  number  = {5},
  pages   = {2307--2359},
  year    = {2010}
}

@InProceedings{domke2012generic,
  title = 	 {Generic Methods for Optimization-Based Modeling},
  author = 	 {Domke, Justin},
  booktitle = 	 {International Conference on Artificial Intelligence and Statistics (AISTATS)},
  year = 	 {2012}
}

@misc{siglip2,
      title={SigLIP 2: Multilingual Vision-Language Encoders with Improved Semantic Understanding, Localization, and Dense Features}, 
      author={Michael Tschannen and Alexey Gritsenko and Xiao Wang and Muhammad Ferjad Naeem and others},
      year={2025},
      eprint={2502.14786},
      archivePrefix={arXiv},
      primaryClass={cs.CV},
      url={https://arxiv.org/abs/2502.14786}, 
}

@ARTICLE{maskvqsc,
  author={Hu, Qiyu and Zhang, Guangyi and Qin, Zhijin and Cai, Yunlong and others},
  journal={IEEE Transactions on Wireless Communications}, 
  title={Robust Semantic Communications With Masked VQ-VAE Enabled Codebook}, 
  year={2023},
  volume={22},
  number={12},
  pages={8707-8722},
  doi={10.1109/TWC.2023.3265201}}

@ARTICLE{Zhang2022AUM,
  author={Zhang, Guangyi and Hu, Qiyu and Qin, Zhijin and Cai, Yunlong and Yu, Guanding and Tao, Xiaoming},
  journal={IEEE Transactions on Communications}, 
  title={A Unified Multi-Task Semantic Communication System for Multimodal Data}, 
  year={2024},
  volume={72},
  number={7},
  pages={4101-4116},
  doi={10.1109/TCOMM.2024.3364990}}

@INPROCEEDINGS{liu2024llava15,
  author={Liu, Haotian and Li, Chunyuan and Li, Yuheng and Lee, Yong Jae},
  booktitle={2024 IEEE/CVF Conference on Computer Vision and Pattern Recognition (CVPR)}, 
  title={Improved Baselines with Visual Instruction Tuning}, 
  year={2024},
  volume={},
  number={},
  pages={26286-26296},
  doi={10.1109/CVPR52733.2024.02484}}

@inproceedings{chen2026kdc,
  author    = {Xingyu Chen and Zihao Feng and Wuqiong Zhao and Jianrong Ding and Ke Sun and Xinyu Zhang},
  title     = {From Bits to Tokens: {Knowledge-Driven} Generative Communication of Multimodal Data},
  booktitle = {23rd USENIX Symposium on Networked Systems Design and Implementation (NSDI 26)},
  year      = {2026},
  month     = may,
  pages     = {191--207},
  address   = {Renton, WA},
  publisher = {USENIX Association},
  isbn      = {978-1-939133-54-0},
  url       = {https://www.usenix.org/conference/nsdi26/presentation/chen-xingyu}
}
